\documentclass[prd,12pt,tightenlines,onecolumn,amssymb,preprintnumbers,nofootinbib,superscriptaddress]{revtex4-2}

\pdfoutput=1

\usepackage{hyperref}
\usepackage{feynmf}
\usepackage{graphicx}
\usepackage{enumitem}
\usepackage{latexsym}
\usepackage{amsfonts}
\usepackage{amssymb}
\usepackage{mathrsfs}
\usepackage{color}
\usepackage{amsmath}
\usepackage{slashed}
\usepackage{dcolumn}
\usepackage{verbatim}
\usepackage{comment}
\usepackage{float}
\usepackage{multirow}
\usepackage{xspace}
\usepackage{orcidlink}
\usepackage[normalem]{ulem}

\definecolor{skyblue}{RGB}{45,120,180}

\def\triumf{TRIUMF, 4004 Wesbrook Mall, Vancouver, BC V6T 2A3, Canada}
\def\glasgow{School of Physics and Astronomy, University of Glasgow, Glasgow G12 8QQ, United Kingdom}
\begin{document}

\title{Neutrino masses from inelastic dark matter in light of LZ}

\author{David McKeen\,\orcidlink{0000-0002-2272-1170}}
\email{mckeen@triumf.ca}
\affiliation{\triumf}

\author{John N. Ng}
\email{misery@triumf.ca}
\affiliation{\triumf}

\author{Douglas Tuckler\,\orcidlink{0000-0002-5656-6551}}
\email{douglas.tuckler@glasgow.ac.uk}
\affiliation{\triumf}
\affiliation{\glasgow}

\author{Martha Ulloa\,\orcidlink{0000-0001-6188-5103}}
\email{mulloacalzonzin@triumf.ca}
\affiliation{\triumf}

\begin{abstract}
We build an inelastic dark matter model that can explain the recent high-energy event seen at the LZ experiment where the dark matter mass splitting is connected at the loop level to the light neutrino mass scale. This involves a spontaneously broken gauged U(1)$_D$ and softly broken global lepton number. Inelastic dark matter scattering is realized through kinetic mixing of the U(1)$_D$ gauge boson with the photon. Explaining the observed scale of neutrino masses and the LZ scattering rate favours dark matter masses below about $500~{\rm GeV}$ and dark photon masses above about $10~{\rm GeV}$ with a kinetic mixing angle above $10^{-3}$. A two-Higgs U(1)$_D$ model allows this to be compatible with terrestrial dark photon searches and strong constraints on neutrinos from dark matter annihilation in the sun.
\end{abstract}
\maketitle

\section{Introduction}
Although the gravitational evidence for dark matter (DM) has accumulated over the past century, we still do not know what its microscopic properties are~\cite{Bozorgnia:2024pwk}. An increasingly sophisticated and sensitive effort to determine what the DM actually {\em is} has so far not yielded conclusive results. Solving this mystery is one of the main goals in physics today.

A classic method to search for DM is direct detection~\cite{Goodman:1984dc}. This uses massive, sensitive detectors deep underground to suppress backgrounds from cosmic rays. These detectors are designed to be able to detect the extremely rare process of a DM particle scattering on (typically) nuclei in the detector through the ${\cal O}(10~{\rm keV})$ of energy deposited by this process. While no conclusive direct detection has been observed so far, the LUX-ZEPLIN (LZ) direct detection experiment has recently published a study focused on high-energy nuclear recoils that contains an event incompatible with known backgrounds~\cite{LZ:2026axp}. LZ is a dual-phase xenon detector making use of two signals, prompt scintillation light (S1) and delayed electroluminescence from electrons drifted from the liquid phase to the gaseous (S2), to distinguish the sought-after nuclear scattering from electron scattering backgrounds. The observed event lies in an interesting region of the S1-S2 plane compatible with a nuclear recoil. The local significance of this event with respect to a background-only hypothesis is $3.4\sigma$ and accounting for ``look elsewhere'' effects reduces this to $2.6\sigma$ globally. Although this is not definitive evidence of non-gravitational DM interactions with standard matter, it is a tantalizing hint and has ignited a flurry of activity trying to explain the observed event with DM scattering~\cite{Fan:2026kxx,Rodd:2026tyn,McCabe:2026crm,deLima:2026shq,Zhu:2026dag,Cerdeno:2026qio,Lee:2026jxl,*Qi:2026vyp,Yin:2026jnn,*Wu:2026nhi,*Freese:2026sga,*Su:2026rwz,*Chattopadhyay:2026ryw,*Yamashita:2026ump,*Nomura:2026qyq,*Visinelli:2026kgt,*DiMauro:2026ldr,*Du:2026guj,*Unwin:2026rdp,*Smirnov:2026aqk,*Gu:2026vto,*Dent:2026bji,*Baer:2026fpy,*Lee:2026wof,*Kotlarski:2026pep,*Liang:2026coz,*Yang:2026wpb,*Wang:2026ytg,*Bisal:2026khf,*Du:2026lpa,*Ahmed:2026qjg,*Alhazmi:2026efz,*Okada:2026eol,*Langhoff:2026ujr,*Lee:2026xxh,*Asadi:2026iot,*Elahi:2026vlm,*Cheung:2026byg,*Yuan:2026djt,*Kumar:2026lgi,*He:2026hqz,*Chattaraj:2026fxn,*Fan:2026hzw,*Chatterjee:2026scv,*Heikinheimo:2026kwp,*Cabo-Almeida:2026uqw,*Okada:2026upm,*Mahapatra:2026glu,*DiMauro:2026ymt,*He:2026idw,*Uttayarat:2026isp,*Palmisano:2026kuj,*Baer:2026yrt,*Das:2026buc,*Ghosh:2026txe,*Le-Yaouanc:2026djt,*Xing:2026civ,*Ge:2026xax,*An:2026pkc,*Arcadi:2026kev,*Nagata:2026pbj,*Okada:2026fef,*De:2026win,*Ahmed:2026com,*Khan:2026zuj,*Sheng:2026tqt,*Chauhan:2026udz,*Sannino:2026hkc,*Khan:2026pgu,*Maier:2026qpr,*Delepine:2026ith,*Gemmell:2026yaw,*Jung:2026otm,*Unwin:2026qep,*Murayama:2026apt,*Langhoff:2026qgo,*Tang:2026lgu,*Girmohanta:2026qzo,*Brdar:2026ukx,*Pallis:2026jdc,*Dutra:2026fng,*Oliveira:2026jtn,*Jho:2026cso,*Jho:2026zzj,*Chanda:2026wdl,*Choudhury:2026qjz,*Jones-Perez:2026lmw,*Roy:2026wzb,*Meissner:2026ooy,*Hor:2026voa,*Freese:2026mfi,*Anwar:2026ffj,*Chakraborti:2026gmu,*Bao:2026mir,*Pradhan:2026inq,*DiMauro:2026syh,*Lee:2026tro,*Wang:2026fcw,*Wang:2026ssg,*Deka:2026zeu,*Sahoo:2026dnw,*Graham:2026huo,*Kim:2026euj,*Tan:2026ljg,*Ibe:2026hyg,*Roy:2026bqn,*Bera:2026ndp,*Dai:2026mbu,*Buttazzo:2026gxa,*Yin:2026egz,*Wang:2026vpx,*Profumo:2026wtb,*Yuan:2026mum,*Shao:2026yio,*Biondini:2026gbl,*Li:2026bkk,*Fang:2026oob,*Rouzbehi:2026sah,Das:2026uyy,*Borah:2026zwf,*Bandyopadhyay:2026gjw,*Lian:2026hpm,*Borah:2026ris,*Paul:2026okh,*CentellesChulia:2026ats,*Ahmed:2026jfv} or other explanations~\cite{Jeesun:2026vzo,*Kannike:2026qyl,*Lee:2026zbr,*Aghaie:2026vsu}.

One of the puzzling features about the event is that it is at a higher-than-expected energy for standard direct detection, at a reconstructed nuclear recoil energy $E_R=(248\pm 23_{\rm stat}\pm 23_{\rm sys})~\rm keV$ while there are no candidate signal events at lower $E_R$. The most well-studied explanation of this is inelastic DM, where the final DM state in the scattering event has a mass that differs from that of the initial by $\Delta m_\chi$. A nonzero $\Delta m_\chi$ changes the kinematics of the scattering so that the spectrum can be suppressed at lower $E_R$ in contrast to the expectation that the event rate is a steeply falling function of $E_R$ for $\Delta m_\chi=0$. Both endothermic $\Delta m_\chi>0$ and exothermic $\Delta m_\chi<0$ scatterings have been proposed as explanations of the LZ event.

In addition to the DM puzzle, the unknown nature of neutrino mass generation is a major puzzle in particle physics. The observation of neutrino flavour oscillations implies that (at least two of) the neutrinos have tiny but finite masses. Neutrino oscillation data tell us that there are two mass scales, corresponding to the ``solar'' and ``atmospheric'' mass splittings, $\sqrt{\Delta m^2_{\odot}}\simeq 0.01~{\rm eV}$ and $\sqrt{\Delta m^2_{\rm atm}}\simeq 0.05~{\rm eV}$, respectively, although the overall mass scale is still unknown. Cosmic microwave background (CMB) measurements limit the sum of the neutrino masses to below $0.17~{\rm eV}$~\cite{ParticleDataGroup:2026mpi,*SPT-3G:2025bzu} while the terrestrial upper bound on the effective $\nu_e$ mass is a bit weaker at $0.45~{\rm eV}$~\cite{KATRIN:2024cdt}. 

In this paper we will study a model where the nonzero DM mass splitting $\Delta m_\chi$ gives rise to the small neutrino masses that we have observed, targeting the solar and atmospheric mass scales. The model involves the spontaneous breaking of a gauged U(1)$_D$ which naturally leads to inelastic DM interactions after the associated gauge boson (a ``dark photon'') kinetically mixes with the photon. The DM and dark photon masses required in this setup are on the smaller and larger ends, respectively, of those considered in similar frameworks to explain the LZ event. This leads to interesting predictions of our model at terrestrial experiments. For other connections between models of neutrino masses and the LZ event, see~\cite{Das:2026uyy,*Borah:2026zwf,*Bandyopadhyay:2026gjw,*Lian:2026hpm,*Borah:2026ris,*Paul:2026okh,*CentellesChulia:2026ats,*Ahmed:2026jfv}.

This paper is organized as follows. In Sec.~\ref{sec:model}, we describe the model and its spectrum and interactions. Section~\ref{sec:cosmo} contains the cosmological history that we consider. In Sec.~\ref{sec:numasses}, we describe neutrino mass generation in this model and its connection to the DM mass splitting. We work out the direct detection signal in Sec.~\ref{sec:dd}. Section~\ref{sec:otherconstraints} works out terrestrial and solar neutrino constraints on the model. We conclude in Sec.~\ref{sec:conc}.

\section{A model with pseudo-Dirac DM and neutrino masses}
\label{sec:model}
The model we study is similar to the one found in Refs.~\cite{Bertoni:2014mva,Batell:2017cmf,Abdelrahim:2025fiz} where a Dirac fermion, $\chi$, was coupled to a Dirac sterile neutrino, $N$, which coupled to the SM through the neutrino portal. In such a setup, the active-sterile neutrino mixing angle, $U$, can be ``large'' while the active neutrinos remain massless, in contrast to the more familiar Type I seesaw relationship between the mixing angle and the light neutrino masses, where $U^2\sim m_\nu/m_N$ with $m_\nu$ and $m_N$ the light and heavy masses, respectively. The Dirac nature of $\chi$ and $N$ implies the existence of two U(1) symmetries that enforce degeneracy of the two pairs of Weyl fermions. We will allow for both  U(1) symmetries to be broken in the dark sector, leading to a small mass splitting of the dark sector fermion which feeds into a sterile neutrino mass splitting at one loop. The resulting sterile neutrino mass splitting gives rise to a nonzero light neutrino mass, through the inverse seesaw mechanism~\cite{Wyler:1982dd,*Mohapatra:1986bd}.

\subsection{Fields and charges}
Our model is organized according to two U(1) symmetries. One of these, U(1)$_L$, is global and we identify it with the lepton number of the SM. The second, U(1)$_D$, is gauged and responsible for the stability of the DM. This local symmetry is spontaneously broken, and its massive force carrier mediates the inelastic scattering of DM on nuclei through its kinetic mixing with the photon.

We decompose the Dirac $N$ and $\chi$ which have charges $(1,0)$ and $(1,1)$ under U(1)$_L$ and U(1)$_D$, respectively, into left-chiral Weyl components $N_L$, $N_R^c$, $\chi_L$, and $\chi_R^c$. In addition to these fermions we also add a complex dark sector scalar $\phi$ which has unit charge under U(1)$_D$ but is uncharged with respect to U(1)$_L$. The charges of these fields under each U(1) are
shown in Table~\ref{tab:charges}.
\begin{table}[t] 
\centering
\begin{tabular}{|c|c|c|}
\hline
 & U(1)$_L$ & U(1)$_D$ \\
\hline
\hline
$N_L$ & $1$ & $0$ \\
$N_R^c$ & $-1$ & $0$ \\
$\chi_L$ & $1$ & $1$ \\
$\chi_R^c$ & $-1$ & $-1$ \\
\hline
$\phi$ & $0$ & $1$ \\
$\rho$ & $-2$ & $-2$ \\
$\sigma$ & $0$ & $-2$ \\
$\sigma^\prime$ & $0$ & $-2$ \\
\hline
\end{tabular}
\caption{The global U(1)$_L$ and gauge U(1)$_D$ charges of the left-chiral fermion fields (top) and scalars (bottom) of the model.}
\label{tab:charges}
\end{table}
Given these charge assignments, $N$ and $\chi$ have Dirac masses $m_N$ and $m_\chi$ as well as Yukawa couplings to one another,
\begin{equation}
-{\cal L}\supset m_N N_R^c N_L+m_\chi\chi_R^c \chi_L+y_{LR}\phi^\ast\chi_L N_R^c+y_{RL}\phi\chi_R^c N_L + {\rm h.c.}\, .
\label{eq:LU1preserving}
\end{equation}
As we will discuss later, $N$ mixes with the active neutrinos which allows for it to decay rapidly on cosmological timescales. At this level U(1)$_D$ conservation renders the lighter of $\chi$ and $\phi$ stable and therefore a dark matter candidate. In what follows, we will assume that this is $\chi$. 

To break U(1)$_L$ and U(1)$_D$ we introduce three scalars, $\rho$, $\sigma$ and $\sigma^\prime$. $\rho$ carries U(1)$_{L,D}$ charges $(-2,-2)$ while $\sigma$ and  $\sigma^\prime$ both have $(0,-2)$.\footnote{It is interesting to note that two Higgs fields, $\sigma$ and $\sigma^\prime$ in this case, are required if the U(1)$_D$ comes from a supersymmetric dark sector~\cite{Chan:2011aa}.} These are also shown in Table~\ref{tab:charges}. The scalar potential of this theory is
\begin{equation}
\begin{aligned}
V&=\sum_i\left(m_i^2\left|S_i\right|^2+\lambda_i \left|S_i\right|^4\right)+\sum_{i<j}\lambda_{ij}\left|S_i\right|^2\left|S_j\right|^2
\\
&\qquad+\Big[-m_{12}^2\sigma^\ast\sigma^\prime+\lambda_5\left(\sigma^\ast\sigma^\prime\right)^2+\lambda_6\left|\sigma\right|^2\sigma^\ast\sigma^\prime+\lambda_7\left|\sigma^\prime\right|^2\sigma^\ast\sigma^\prime
\\
&\qquad+A\,\sigma\phi^2+A^\prime\,\sigma^\prime\phi^2+\mu_{\rho\sigma}^2\rho^\ast\sigma+\mu_{\rho\sigma^\prime}^2\rho^\ast\sigma^\prime+ {\rm h.c.}\Big]\, ,
\end{aligned}
\end{equation}
where the sums run over $S=(\phi,\rho,\sigma,\sigma^\prime)$. We work in a basis in which $\sigma$ gets a vev, $\langle\sigma\rangle=v_\sigma/\sqrt2$, and $\sigma^\prime$ does not, with $m_\sigma^2<0$. In this case $m_{12}$ is determined by $\lambda_6$. Assuming that $m_\rho^2>0$, the soft U(1)$_L$-breaking term $\mu_{\rho\sigma}^2$ induces a small $\rho$ vev, $\langle\rho\rangle=v_\rho/\sqrt2$, with $v_\rho\simeq \mu_{\rho\sigma}^2v_\sigma/m_\rho^2$. Below, we will discuss the resulting spectrum and relevant interactions that arise given this pattern of symmetry breaking.

\subsection{Scalar spectrum and interactions}
Given the spontaneous breaking of U(1)$_D$, its gauge boson, $A_D$, obtains a mass
\begin{equation}
m_{A_D}=2g_D\sqrt{v_\rho^2+v_\sigma^2}\simeq 2g_D v_\sigma\, ,
\label{eq:mZD}
\end{equation}
eating the Goldstone associated with $\rho$ and (mostly) $\sigma$. There is a physical excitation of the $\sigma$ with a mass roughly $\sqrt{2\lambda_\sigma}v_\sigma$. The two scalar components of $\sigma^\prime$ are physical and (assuming for simplicity no CP violation) they are split into a scalar, $h^\prime$, and pseudoscalar, $a^\prime$,  with masses
\begin{equation}
\begin{aligned}
m_{h^\prime,a^\prime}^2 \simeq m_{\sigma^\prime}^2\pm\lambda_5v_\sigma^2\, .
\end{aligned}
\end{equation}
In the mass basis, these couple off-diagonally to the U(1)$_D$ gauge boson through
\begin{equation}
\mathcal L\supset2g_D\,A_D^\mu\big(a'\partial_\mu h'-h'\partial_\mu a'\big)\, .
\label{eq:ZHA}
\end{equation}
We will see below that this interaction mediates the leading $A_D$ decay mode, $A_D\to h^\prime a^\prime$.

The components of $\rho$ both have masses that are roughly $m_\rho$. For simplicity, we assume $m_\rho>m_{A_D}/2$ so that $A_D\to h^\prime a^\prime$ remains the main $A_D$ decay mode.

In the presence of the trilinear $A$ and $v_\sigma\neq 0$, the complex $\phi$ is split into a pair of real scalars, $\phi_{\ell,h}$ of masses
\begin{equation}
m^2_{\ell,h}=M^2_\phi\mp\frac{\Delta m^2_\phi}{2}\, ,\quad M^2_\phi=m_\phi^2+\frac12\lambda_{\phi\sigma}v_\sigma^2+\frac12\lambda_{\phi\rho}v_\rho^2,\quad \Delta m^2_\phi=2\sqrt2\left|A\right| v_\sigma\, .
\end{equation}
Requiring that the vacuum with $v_{\rho,\sigma}\neq 0$ and $\langle\phi\rangle=0$ is the global minimum sets an upper bound on $\left|A\right|$, or equivalently on $\Delta m^2_\phi$. In the limit that the mixed quartics are negligible, this limit is
\begin{equation}
\left|A\right|<{\rm min}\left[\frac{m_\phi^2}{\sqrt2 v_\sigma},\left(\lambda_\phi\lambda_\sigma\right)^{1/4}\sqrt{2\left(m_\phi^2-v_\sigma^2\sqrt{\lambda_\phi\lambda_\sigma}\right)}\right]\, .
\label{eq:Amax}
\end{equation}
This condition and the limit $v_\sigma<m_{A_D}/(2g_D)$ that follows from Eq.~(\ref{eq:mZD}) set the upper bound on the $\phi$ mass splitting in this setup.

\subsection{Fermion spectrum and interactions}
In addition to the terms in~(\ref{eq:LU1preserving}), interactions between $\rho$ and the components of $\chi$ are allowed,
\begin{equation}
-{\cal L}\supset f_{L}\rho\chi_L \chi_L+f_{R}\rho^\ast\chi_R^c \chi_R^c + {\rm h.c.}\, ,
\end{equation}
where $f_{L,R}$ are Yukawa coupling strengths. In the presence of a nonzero $\rho$ vev, $\chi_L$ and $\chi_R^c$ obtain Majorana masses,
\begin{equation}
\delta_{L,R}=\sqrt2f_{L,R}v_\rho\, ,
\end{equation}
which split them into two states $\chi_{1,2}$ with masses $m_{1,2}=m_\chi\mp\Delta m_\chi/2$ and mass splitting
\begin{equation}
\Delta m_\chi=\left|\delta_{L}+\delta_{R}\right|\, .
\end{equation}
Up to corrections of order $\Delta m_\chi/m_\chi$, which we will always take to be small, the mass eigenstates are
\begin{equation}
\chi_1=\frac{i\left(-\chi_L+\chi_R^c\right)}{\sqrt2}\, ,\quad \chi_2=\frac{\chi_L+\chi_R^c}{\sqrt2}\, .
\end{equation}
In the fermion mass basis, the coupling to $A_D$ is mainly off-diagonal,
\begin{equation}
{\cal L}\supset ig_DA_D^\mu\left(\chi_2^\dagger\bar\sigma_\mu\chi_1-\chi_1^\dagger\bar\sigma_\mu\chi_2\right)\, ,
\label{eq:ZDchicoupling}
\end{equation}
with diagonal couplings that are suppressed by a factor $(\delta_L-\delta_R)/m_\chi$.

All of the fields that obtain vevs have an even U(1)$_D$ charge which leaves a remnant $\mathbb{Z}_2$ preserved under which $\chi$ and $\phi$ are odd. The lightest of these states is therefore stable. In what follows, we will take this to be $\chi_1$. 

\section{Cosmological history}
\label{sec:cosmo}
The lightest $\mathbb{Z}_2$-odd state is absolutely stable and could therefore be a DM candidate. As mentioned above, we will take this to be $\chi_1$. Depending on the thermal history, mass splitting $\Delta m_\chi$, and interactions, $\chi_2$ can be either parametrically long- or short-lived compared to the age of the Universe. We will analyze both of these situations below.

In general, the U(1)$_D$ gauge boson kinetically mixes with SM hypercharge,
\begin{equation}
{\cal L}\supset\frac{\epsilon}{2\cos\theta_W}B_{\mu\nu}F_D^{\mu\nu}\, ,
\label{eq:kinmix}
\end{equation}
with $\epsilon$ parameterizing the strength of this kinetic mixing. As we will see below, we will focus on $m_{A_D}\sim 10~{\rm GeV}$ and $\epsilon\sim10^{-2}$. Unless the reheating temperature was quite low, these parameters are sufficient to bring $A_D$ into chemical equilibrium at early times in the Universe's history. Given that the $g_D$ we will be considering is of order 0.3, $A_D$ scattering brings $\chi$ and $\bar\chi$ into chemical equilibrium. 

We will be considering values of $m_N>2m_\chi$ so that $\chi\bar\chi\to\nu N$ is kinematically forbidden. The resulting DM abundance is therefore determined by freeze-out of the $\chi$-number-changing process $\chi\bar\chi\leftrightarrow A_DA_D$, which depends only on dark sector couplings and not on the connection to the SM~\cite{Pospelov:2007mp,*Pospelov:2008jd,*Arkani-Hamed:2008hhe}. Since we will be taking $\Delta m_\chi/m_\chi\sim 10^{-6}$, the mass splitting is negligible in determining the resulting DM abundance and we can simply treat $\chi$ as a Dirac fermion during this epoch. Taking $m_\rho<m_\chi$, the $\chi\bar\chi\to A_DA_D$ annihilation cross section is
\begin{equation}
\langle\sigma v\rangle_{\chi\bar\chi\to A_DA_D}\simeq\frac{g_D^4}{16\pi m_\chi^2}\, .
\end{equation}
There are also contributions from $s$-channel annihilation to pairs of the scalar fields $\sigma$ (or to $A_D\sigma_{\rm phys}$ through Goldstone equivalence), $\sigma^\prime$ and $\rho$. Each of those contributes a factor of $g_D^4/16\pi m_\chi^2$ to the thermally averaged cross section so that the total cross section relevant for freeze-out is
\begin{equation}
\langle\sigma v\rangle\simeq\frac{g_D^4}{4\pi m_\chi^2}\simeq 4.4\times 10^{-26}~\frac{\rm cm^3}{\rm s}\left(\frac{g_D}{0.26}\right)^4\left(\frac{300~\rm GeV}{m_\chi}\right)^2\, .
\label{eq:FO}
\end{equation}
We have normalized the cross section on parameters that give a cross section compatible with the correct freeze-out abundance of Dirac DM in the $100~\rm GeV$ to $1~\rm TeV$ mass range~\cite{Saikawa:2020swg}. The DM abundance is fixed at a temperature $T\sim m_\chi/20$ through this ``secluded'' freeze-out as an equal proportion of $\chi_1$ and $\chi_2$ mass eigenstates.

To estimate the relative fraction of $\chi_1$ and $\chi_2$ at late times, one needs to determine the temperature at which the DM kinetically decouples from the SM plasma. Kinetic equilibrium of the dark matter is maintained until times parametrically later than freeze-out through scattering on electrons, $\chi_{1,2}e\to\chi_{2,1}e$. The momentum relaxation rate for this process is~\cite{Gondolo:2012vh,Bertoni:2014mva}
\begin{equation}
\begin{aligned}
\gamma &=\frac{2}{3m_\chi T}\int\frac{d^3k}{(2\pi)^3}f(k/T)\left[1-f(k/T)\right] \int_{-4k^2}^0dt(-t)\frac{d\sigma}{dt}
\\
&\simeq \frac{630\zeta(7)}{\pi^2}\frac{\alpha \epsilon^2 g_D^2 T^6}{m_\chi m_{A_D}^4}\, .
\end{aligned}
\end{equation}
This is equal to the Hubble rate, $H=1.67\sqrt{g_\star}T^2/M_{\rm Pl}$, with $g_\star$ the effective number of degrees of freedom and the Planck mass $M_{\rm Pl}=1.2\times10^{19}~\rm GeV$ at
\begin{equation}
\begin{aligned}
T_{\rm kd}\simeq36~{\rm MeV}\left(\frac{m_\chi}{300~{\rm GeV}}\right)^{1/4}\left(\frac{m_{A_D}}{10~{\rm GeV}}\right)\left(\frac{0.26}{g_D}\right)^{1/2}\left(\frac{5\times10^{-3}}{\epsilon}\right)^{1/2}\, .
\end{aligned}
\label{eq:Tkd}
\end{equation}
(For this range of parameter space, scattering on $A_D$ decouples at a few hundred MeV.) Below this, the DM temperature is related to that of the SM plasma via $T_\chi\simeq T^2/T_{\rm kd}$. The fraction of the DM in the heavy state, $f_2$, can change from its initial value of $1/2$ via annihilation, $\chi_2\chi_2\to\chi_1\chi_1$. The equation governing the evolution of $f_2$ is~\cite{deLima:2026shq}
\begin{equation}
\begin{aligned}
\frac{df_2}{dT}&=\frac{\langle\sigma v\rangle_{2\to1}n_\chi}{HT}\left[f_2^2-(1-f_2)^2e^{-2\Delta m_\chi/T_\chi}\right]
\, ,
\end{aligned}
\end{equation}
where the annihilation cross section is
\begin{equation}
\begin{aligned}
\langle\sigma v\rangle_{2\to1}&\simeq\frac{g_D^4m_\chi\sqrt{2m_\chi\Delta m_\chi}}{4\pi(m_{A_D}^2+2m_\chi\Delta m_\chi)^2}\simeq\frac{g_D^4m_\chi\sqrt{2m_\chi\Delta m_\chi}}{4\pi m_{A_D}^4}\, ,
\end{aligned}
\end{equation}
which is much larger than the cross section of Eq.~(\ref{eq:FO}) that determines DM freeze-out. Assuming that $\chi$ and $\bar\chi$ make up the entirety of the measured dark matter, the $2\to1$ conversion rate through this process is
\begin{equation}
\begin{aligned}
\Gamma_{2\to1}&\sim \langle\sigma v\rangle_{2\to1} n_\chi
\\
&\sim\frac{10^{-23}\,T^3}{\rm MeV^2}\left(\frac{g_D}{0.26}\right)^4\left(\frac{m_\chi}{300~\rm GeV}\right)^{1/2}\left(\frac{\Delta m_\chi}{300~\rm keV}\right)^{1/2}\left(\frac{10~\rm GeV}{m_{A_D}}\right)^4\left(\frac{g_s}{10.75}\right)
\, ,
\end{aligned}
\end{equation}
with $g_s$ the effective number of entropic degrees of freedom. This is equal to the Hubble rate at $T\sim 20~\rm MeV$. This temperature is quite close to the kinetic decoupling temperature in Eq.~(\ref{eq:Tkd}) which means that this process does not effectively deplete the heavy DM population and $f_2\sim{\cal O}(1/2)$ from temperatures of about $10~\rm MeV$.

A heavy fraction this large surviving to the present day would, through exothermic down-scattering, overwhelm the endothermic direct detection signal that we will later explore. However, $\chi_2$ is not absolutely stable. In this model, only the lightest $\mathbb{Z}_2$-odd state, $\chi_1$, is stable and $\chi_2$ decays. Since we will be concentrating on mass splittings $\Delta m_\chi<2m_e$, the leading decay mode given the interactions we have considered for $\chi_2$ is to $\chi_1$ and 3 photons or a neutrino pair. The 3 photon rate was computed in Ref.~\cite{Krnjaic:2025zjl} to be
\begin{equation}
\begin{aligned}
\Gamma_{\chi_2\to\chi_1+3\gamma}&=\frac{17\alpha^4\epsilon^2g_D^2\Delta m_\chi^{13}}{3^7\times5^4\times7\times11\times13\,\pi^5m_{A_D}^4m_e^8}
\\
&=\frac{1}{10^{24}~\rm sec}\left(\frac{\epsilon}{5\times10^{-3}}\right)^2\left(\frac{g_D}{0.26}\right)^2\left(\frac{\Delta m_\chi}{300~{\rm keV}}\right)^{13}\left(\frac{10~{\rm GeV}}{m_{A_D}}\right)^4\, ,
\end{aligned}
\end{equation}
and the $\chi_2\to\chi_1(A_D^\ast\to\nu\bar\nu)$ rate is~\cite{Batell:2009vb}
\begin{equation}
\begin{aligned}
\Gamma_{\chi_2\to\chi_1(A_D^\ast\to\nu\bar\nu)}&=\frac{1}{6\times 10^{30}~\rm sec}\left(\frac{\epsilon}{5\times10^{-3}}\right)^2\left(\frac{g_D}{0.26}\right)^2\left(\frac{\Delta m_\chi}{300~{\rm keV}}\right)^9\left(\frac{10~{\rm GeV}}{m_{A_D}}\right)^4\, .
\end{aligned}
\end{equation}
These partial lifetimes are too long to efficiently deplete the $\chi_2$ fraction today. 

\begin{figure}[t]
\begin{center}
\includegraphics[width=0.7\textwidth]{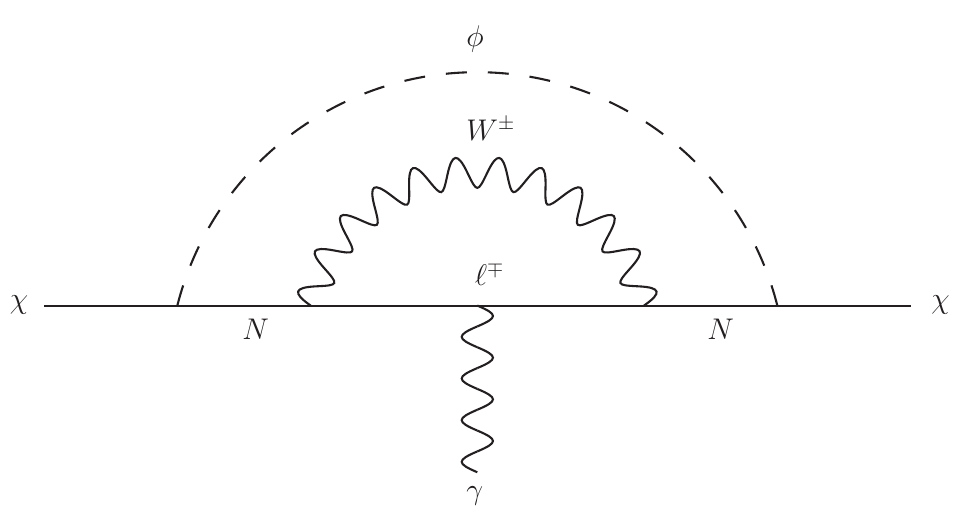}
\caption{A two-loop contribution to the $\chi$ transition dipole that leads to $\chi_2\to\chi_1\gamma$.}
\label{fig:2loop}
\end{center}
\end{figure}

However, in this model there is a contribution to the $\chi_2$-$\chi_1$ transition magnetic moment at two loops involving $W^\pm$ and charged lepton exchange. A representative diagram is shown in Fig.~\ref{fig:2loop}.
A rough estimate of this gives
\begin{equation}
\begin{aligned}
\mu_{\rm tr}&\sim\frac{e g_2^2U^2}{(16\pi^2)^2}{\rm Re}(y_{LR}y_{RL}^\ast)\frac{m_N}{m_W^2}
\\
&\sim 10^{-10}\,{\rm GeV}^{-1}\left(\frac{U^2}{10^{-3}}\right)\left(\frac{m_N}{1\,{\rm TeV}}\right)\left(\frac{y_{LR}}{0.7}\right)\left(\frac{y_{RL}}{0.7}\right)\, ,
\end{aligned}
\end{equation}
with $g_2$ the weak coupling and we have normalized the parameters on values motivated below. The partial rate for $\chi_2\to\chi_1\gamma$ is
\begin{equation}
\begin{aligned}
\Gamma_{\chi_2\to\chi_1\gamma}&=\frac{\mu_{\rm tr}^2\Delta m_\chi^3}{\pi}=\frac{1}{7.4\times10^{6}~\rm sec}\left(\frac{\Delta m_\chi}{300~{\rm keV}}\right)^{3}\left(\frac{\mu_{\rm tr}}{10^{-10}~{\rm GeV}^{-1}}\right)^2\, .
\end{aligned}
\label{eq:dipolerate}
\end{equation}
Thus a dipole of the order of our estimate is sufficient to deplete the $\chi_2$ population before recombination. It is also worth pointing out that if $\chi$ couples to the matter with U(1)$_D$ and electric charges that generates the kinetic mixing in Eq.~(\ref{eq:kinmix}) a transition dipole is generated at one-loop order (in a manner similar to what was proposed in Ref.~\cite{Zhu:2026dag}). As long as this matter is not much heavier than $\sim 10^{12}~{\rm GeV}$ it would also deplete the $\chi_2$ sufficiently early.

In Sec.~\ref{sec:dd}, we will assume that the DM is entirely in the $\chi_1$ state ($f_2\simeq 0$) and study the endothermic $\chi_1\to\chi_2$ direct detection signal. An exothermic $\chi_2\to\chi_1$ signal is possible, at the cost of complicating the cosmological history from the simple secluded freeze-out presented here~\cite{deLima:2026shq}. Other explanations of the DM abundance are of course possible such as a matter-antimatter asymmetry; see, e.g., Ref.~\cite{Cerdeno:2026qio}.

\section{Neutrino masses}
\label{sec:numasses}
\begin{figure}[t]
\begin{center}
\includegraphics[width=0.9\textwidth]{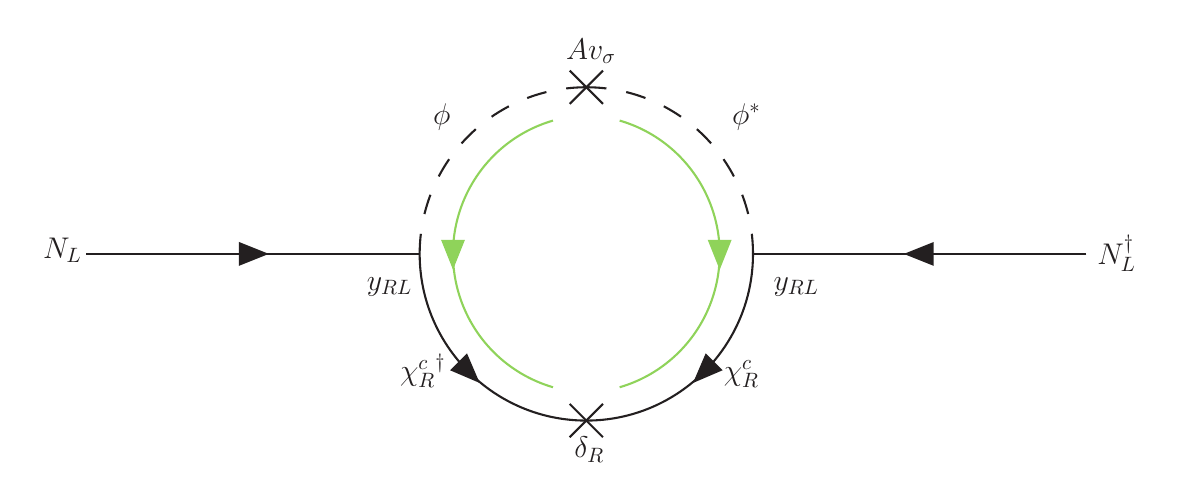}
\caption{The one-loop contribution to the $N_L$ Majorana mass. The green arrows indicate the direction of U(1)$_D$ flow and the black arrows show the flow of lepton number. The crosses represent insertions of the U(1)$_D$- and U(1)$_L$-breaking interactions.}
\label{fig:loop}
\end{center}
\end{figure}

Given the coupling choices above, at tree level $N$ has only a Dirac mass. However, given the U(1)$_{L,D}$ breaking in the $\chi$/$\phi$ sector and their Yukawa couplings to $N$, Majorana masses for $N$ are generated at one loop in a ``scotogenic''-type way (see, e.g.,~\cite{Ma:2006km,*Ma:2009gu,*Dev:2012sg,*Farzan:2012ev,*Merle:2015ica,*Ahriche:2016acx,*Konar:2020wvl,*Nomura:2021adf,*Abada:2021yot,*Huong:2026qyn} for similar scenarios),
\begin{equation}
-{\cal L}_{\rm eff}\supset \frac12\mu_L N_L N_L + \frac12\mu_R N_R^c N_R^c+ {\rm h.c.}
\end{equation}
A representative diagram is shown in Fig.~\ref{fig:loop}.
The resulting $N_L$ Majorana mass in the limit that $M_\phi\gg m_\chi$ is
\begin{equation}
\begin{aligned}
\mu_L&\simeq \frac{y_{RL}^2\delta_R}{32\pi^2}\frac{\Delta m_\phi^2}{M_\phi^2}=95~{\rm eV}\left(\frac{\delta_R}{300~{\rm keV}}\right)\left(\frac{\xi}{0.1}\right)\, ,
\end{aligned}
\label{eq:oneloop_mL}
\end{equation}
with
\begin{equation}
\xi\equiv\frac{y_{RL}^2\Delta m_\phi^2}{M_\phi^2}=\frac{2y_{RL}^2\Delta m_\phi^2}{m_h^2+m_\ell^2}\, .
\end{equation}
$N_R$'s Majorana mass takes a similar form with $y_{RL}\to y_{LR}$ and $\delta_R\to\delta_L$.

If we identify U(1)$_L$ with the lepton number of the SM, then the choices of charges allow for Yukawa couplings of the sterile neutrino to the SM lepton doublet and the Higgs,
\begin{equation}
-{\cal L}\supset \lambda LHN_R^c + {\rm h.c.}\to m_D\nu N_R^c+ {\rm h.c.}\, ,
\end{equation}
with a Dirac mass $m_D=\lambda \langle H\rangle$ after electroweak symmetry breaking. For simplicity we work in a model with just one flavour of SM lepton. Given this coupling as well as the Dirac and Majorana masses of the sterile neutrino, this results in the neutrino mass matrix~\cite{Wyler:1982dd,*Mohapatra:1986bd}
\begin{equation}
-{\cal L}\supset\frac12\begin{pmatrix}
\nu & N_R^c & N_L
\end{pmatrix}
\begin{pmatrix}
0 & m_D & 0 \\
m_D & \mu_R & m_N \\
0 & m_N & \mu_L
\end{pmatrix}
\begin{pmatrix}
\nu \\
N_R^c \\
N_L
\end{pmatrix} + {\rm h.c.}
\end{equation}
Assuming that $\mu_{L,R},m_D\ll m_N$, the mass eigenstates are therefore a mostly sterile, nearly Dirac fermion $N$ with mass approximately $m_N$ and a light, mostly active neutrino with mass
\begin{equation}
m_\nu\simeq U^2\mu_L \, ,
\end{equation}
written in terms of the active-sterile mixing angle $U\simeq m_D/m_N$. Since we are considering $m_N>2m_\chi\sim{\cal O}({\rm TeV})$, the main constraints on $U^2$ come from bounds on an apparent lack of unitarity in the neutrino mixing matrix. These are currently at the level $U^2\lesssim 10^{-3}$~\cite{Blennow:2023mqx}. Although at this level of analysis, only one mostly active neutrino obtains a small mass, fully accounting for the neutrino oscillation data requires that at least one more light neutrino obtain a mass. A straightforward extension of this scenario could do so.

\begin{figure}[t]
\begin{center}
\includegraphics[width=0.8\textwidth]{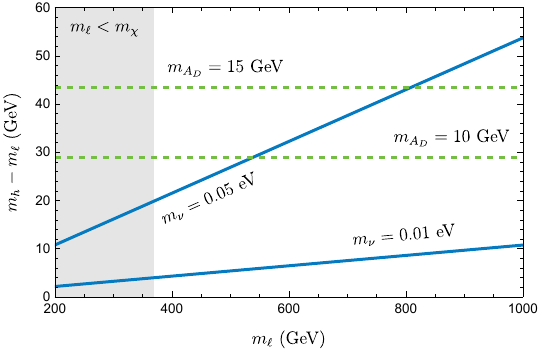}
\caption{The blue curves show values of the light $\phi$ mass, $m_\ell$, and $\phi$ mass splitting, $m_h-m_\ell$, that result in $m_\nu=\sqrt{\Delta m^2_{\odot}}=0.01\,{\rm eV}$ or $\sqrt{\Delta m^2_{\rm atm}}=0.05\,{\rm eV}$ with $y_{RL}=0.7$, $U^2=10^{-3}$, and $\delta_R=300\,{\rm keV}$. The maximal mass splittings allowed by the stability of the scalar potential, cf. Eq.~(\ref{eq:Amax}), are also shown as green dashed lines for $\lambda_\phi=\lambda_\sigma=0.7$, $m_{A_D}=10$ and $15\,{\rm GeV}$ with $g_D=0.29$, corresponding to $m_\chi=370\,{\rm GeV}$. The region $m_\ell<m_\chi$, where $\chi$ is no longer a DM candidate, is shaded.}
\label{fig:mnu}
\end{center}
\end{figure}

Given the one-loop contribution to the sterile neutrino Majorana mass, $\mu_L$, in Eq.~(\ref{eq:oneloop_mL}), the light neutrino mass is
\begin{equation}
\begin{aligned}
m_\nu&\simeq 0.095~{\rm eV}\left(\frac{\delta_R}{300~{\rm keV}}\right)\left(\frac{U^2}{10^{-3}}\right)\left(\frac{\xi}{0.1}\right)\, .
\end{aligned}
\end{equation}
Obtaining neutrino masses on the order of the observed solar and atmospheric neutrino mass splittings, $\sqrt{\Delta m^2_{\odot}}$ to $\sqrt{\Delta m^2_{\rm atm}}$ therefore requires
\begin{equation}
\begin{aligned}
1.1\times10^{-2}\left(\frac{300~{\rm keV}}{\delta_R}\right)\left(\frac{10^{-3}}{U^2}\right)\lesssim \xi \lesssim 5.2\times10^{-2}\left(\frac{300~{\rm keV}}{\delta_R}\right)\left(\frac{10^{-3}}{U^2}\right)\, .
\end{aligned}
\end{equation}
To determine whether this is feasible in this model we can make use of the inequality in Eq.~(\ref{eq:Amax}) in the regime $M_\phi\simeq m_\phi\gg v_\sigma$ along with $v_\sigma<m_{A_D}/2g_D$ and $m_\chi<M_\phi$ to write
\begin{equation}
\begin{aligned}
\xi&=\frac{y_{RL}^2\Delta m_\phi^2}{M_\phi^2}\simeq\frac{2\sqrt2 y_{RL}^2Av_\sigma}{m_\phi^2}\lesssim \frac{4y_{RL}^2(\lambda_\phi\lambda_\sigma)^{1/4} v_\sigma}{m_\phi}<\frac{2y_{RL}^2(\lambda_\phi\lambda_\sigma)^{1/4} m_{A_D}}{g_D m_\chi}\, .
\end{aligned}
\end{equation}
We can use Eq.~(\ref{eq:FO}) to replace $g_D$ with $m_\chi$ and the freeze-out cross section to write the last term as
\begin{equation}
\begin{aligned}
&4.5\times10^{-2}\left(\frac{y_{RL}}{0.5}\right)^2\left(\frac{\lambda_\phi}{0.5}\right)^{1/4}\left(\frac{\lambda_\sigma}{0.5}\right)^{1/4}
\\
&\qquad\times\left(\frac{m_{A_D}}{10~\rm GeV}\right)\left(\frac{300~\rm GeV}{m_\chi}\right)^{3/2}\left(\frac{\langle\sigma v\rangle}{4.4\times10^{-26}~\rm cm^3/s}\right)^{-1/4}\, .
\end{aligned}
\end{equation}
Thus, to explain the light neutrino masses, it is difficult to push the dark photon mass below about $10~{\rm GeV}$ and the DM mass far above $500~{\rm GeV}$ while keeping the DM mass splitting below around $500~{\rm keV}$ unless we choose $y_{RL}^2(\lambda_\phi\lambda_\sigma)^{1/4}$ somewhat large. To illustrate this, in Fig.~\ref{fig:mnu}, we show the light $\phi$ component mass, $m_\ell$, and the $\phi$ mass splitting, $m_h-m_\ell$, that give rise to light neutrino masses equal to $\sqrt{\Delta m^2_{\odot}}$ or $\sqrt{\Delta m^2_{\rm atm}}$, fixing $y_{RL}=0.7$, $U^2=10^{-3}$, and $\delta_R=300\,{\rm keV}$. We also show the maximally allowed mass splitting that comes from Eq.~(\ref{eq:Amax}) for $\lambda_\phi=\lambda_\sigma=0.7$, $m_{A_D}=10$ and $15\,{\rm GeV}$ for a benchmark  $g_D=0.29$, which is the gauge coupling required for thermal freeze-out at $m_\chi=370\,{\rm GeV}$.

Going beyond the rough bounds above and obtaining the correct neutrino masses could potentially be achieved by some amount of tuning of the DM mass splitting, a heavy sterile neutrino closer to the limit on its mixing angle, or pushing the scalar potential closer to the bounds of stability. However, as we will see in the next section, we do not necessarily need to resort to these to explain the LZ event while also not running afoul of other constraints.

\section{Direct detection}
\label{sec:dd}
As seen in Eq.~(\ref{eq:ZDchicoupling}), $A_D$ primarily couples off-diagonally to the pseudo-Dirac DM mass eigenstates. Given this interaction and the kinetic mixing of Eq.~(\ref{eq:kinmix}), the DM can scatter on nuclei, leading to a direct detection signal. We will explore this inelastic DM model as an explanation of the high-energy event seen at LZ. We take the present-day DM to be entirely made up of the lighter state, $\chi_1$, with endothermic $\chi_1\to\chi_2$ scattering at direct detection experiments such as LZ.

To achieve an appreciable signal, the mass of $A_D$ must be below around $50~\rm GeV$. In this case, kinetic mixing with hypercharge leads to its coupling to SM fermions being proportional to their electric charges but reduced by a factor of the kinetic mixing angle. For direct detection, the relevant coupling then is to protons,
\begin{equation}
{\cal L}_{\rm eff}\supset \epsilon\, e\, A_D^{\mu}\bar p\gamma_\mu p\, .
\end{equation}
The resulting cross section for DM moving with nonrelativistic velocity $v_\chi$ to scatter on a nucleus at rest of charge $Z$ and mass $M_N$ is
\begin{equation}
\frac{d\sigma}{dE_R}\simeq\frac{M_N\sigma_p}{2\mu_{p\chi}^2v_\chi^2}Z^2\left|F(2M_NE_R)\right|^2 \, ,
\end{equation}
with $E_R$ the nuclear recoil energy and $\mu_{p\chi}\simeq m_p\ll m_\chi$ the DM-proton reduced mass. $F(Q^2)$ is the nuclear form factor evaluated at $Q^2=2M_NE_R$ normalized to $F(0)=1$. The reference cross section $\sigma_p$ depends on the microphysics of the scattering,
\begin{equation}
\begin{aligned}
\sigma_p&=\frac{4\alpha\epsilon^2 g_D^2\mu_{p\chi}^2}{m_{A_D}^4}=1.68\times 10^{-39}~{\rm cm}^2\left(\frac{\epsilon}{5\times10^{-3}}\right)^2\left(\frac{10~\rm GeV}{m_{A_D}}\right)^4\left(\frac{g_D}{0.26}\right)^2
\\
&\simeq 1.68\times 10^{-39}~{\rm cm}^2\left(\frac{\epsilon}{5\times10^{-3}}\right)^2\left(\frac{10~\rm GeV}{m_{A_D}}\right)^4\left(\frac{m_\chi}{300~\rm GeV}\right)\sqrt{\frac{\langle\sigma v\rangle}{4.4\times10^{-26}~{\rm cm^3/s}}}\, ,
\end{aligned}
\end{equation}
where we have used Eq.~(\ref{eq:FO}) to exchange $g_D$ for the $\chi$ annihilation cross section relevant for thermal freeze-out. Specializing to the case of scattering on xenon and using a local DM energy density of $0.3\,{\rm GeV/cm^3}$, the rate of DM scattering per unit mass is
\begin{equation}
\begin{aligned}
\frac{dR}{dE_R}&\simeq\frac{873}{\rm ton\times yr \times keV}\left(\frac{\sigma_p}{10^{-39}~\rm cm^2}\right)\left(\frac{300~\rm GeV}{m_\chi}\right)\sum_i f_i\left|F_i(2M_iE_R)\right|^2\int_{v_{{\rm min},i}}^1 \!\!\!\!\!\!\!\! d^3v_\chi \frac{f(v_\chi)}{v_\chi}
\\
&\simeq\frac{1467}{\rm ton\times yr \times keV}\left(\frac{\epsilon}{5\times10^{-3}}\right)^2\left(\frac{10~\rm GeV}{m_{A_D}}\right)^4\sqrt{\frac{\langle\sigma v\rangle}{4.4\times10^{-26}~{\rm cm^3/s}}}
\\
&\qquad\qquad\times\sum_i f_i\left|F_i(2M_iE_R)\right|^2\int_{v_{{\rm min},i}}^1 \!\!\!\!\!\!\!\! d^3v_\chi \frac{f(v_\chi)}{v_\chi}\, ,
\end{aligned}
\label{eq:dRdER}
\end{equation}
with $f(v_\chi)$ the normalized DM velocity distribution and again using Eq.~(\ref{eq:FO}) in the second line. The sum in this expression runs over the isotopes $i$ of xenon of mass $M_i$ with mass fraction $f_i$, $\sum_i f_i=1$. The lower limit of the velocity integration for inelastic DM scattering depends sensitively on the kinematics of the scattering process,
\begin{equation}
v_{{\rm min},i}=\sqrt{\frac{M_{i}E_R}{2\mu_{A_i\chi}^2}}\left(1+\frac{\mu_{A_i\chi}\Delta m_\chi}{M_{i}E_R}\right)\, ,
\end{equation}
with $\mu_{A_i\chi}=M_i m_\chi/(M_i+m_\chi)$ the reduced mass of the DM and the target nucleus.

For the Galactic DM velocity distribution we use the Standard Halo Model (SHM) and consider an escape velocity of $v_{\rm esc}=544\,{\rm km/s}$ and take both the characteristic velocity of the Maxwellian distribution and the local circular velocity to be $v_0=v_{\rm circ}=238\,{\rm km/s}$, following the recommendations of Ref.~\cite{Baxter:2021pqo}. As highlighted in Refs.~\cite{Rodd:2026tyn,OHare:2026nqi,*Bozorgnia:2026emp,*Das:2026jsq}, the choice of the escape velocity in the SHM, and the high-velocity DM component generally, can significantly affect the expected number of events for inelastic DM scattering. We include annual modulation following the prescription of Ref.~\cite{Freese:2012xd}, taking the Earth's orbital speed to be $29.8\,{\rm km/s}$. Rather than using a sinusoidal approximation for the laboratory speed, we compute it directly from the Sun's and Earth's velocity vectors in Galactic coordinates. The laboratory velocity relative to the Galactic rest frame is then given by $\mathbf{v}_{\rm lab}(t)=\mathbf{v}_\odot+\mathbf{v}_\oplus(t)$, where $\mathbf{v}_{\odot}$ is the velocity of the Sun relative to the Galactic rest frame and $\mathbf{v}_{\oplus}(t)$ is the Earth's orbital velocity relative to the Sun. $\left|\mathbf{v}_{\rm lab}\right|$ attains its maximum of approximately $266.5\,{\rm km/s}$ around June 1. The mean inverse speed, $\eta(v_{\rm min},t)$, is computed following Appendix B of Ref.~\cite{McCabe:2010zh}, assuming a sharply truncated Maxwellian distribution ($\beta=0$), and is subsequently averaged over the year.

Regarding the nuclear response, the nuclear structure factors for spin-independent (SI) scattering have been calculated in Refs.~\cite{Vietze:2014vsa, Duda:2006uk}. In our analysis, we consider inelastic DM scattering through SI interactions. We use the Helm form factor, given by
\begin{equation}
    F^2(E_R) = \left(\dfrac{3j_1(Qr_i)}{Qr_i}\right)^2 e^{-Q^2s^2}\, .
\end{equation}
Here, $Q=\sqrt{2M_iE_R}$ is the momentum transfer, $M_i$ is the mass of the target nucleus, $r_i$ is the effective nuclear radius, and $s$ is the nuclear surface thickness. The function $j_1(Qr_i)$ is the spherical Bessel function of the first kind of order one,
\begin{equation}
    j_1(Qr_i)=\dfrac{\sin(Qr_i)}{(Qr_i)^2}
    -\dfrac{\cos(Qr_i)}{Qr_i}\, .
\end{equation}
Following the parametrization described in Ref.~\cite{Duda:2006uk}, we take $s=0.9\,{\rm fm}$, $a=0.52\,{\rm fm}$, and $c=(1.23A^{1/3}-0.60)\,{\rm fm}$, where $A$ is the nuclear mass number. The effective nuclear radius is then given by \( r_i^2=c^2+(7/3) \,\pi^2a^2-5s^2\).

We determine the preferred regions of $m_\chi$ and $\Delta m_\chi$ to explain the LZ data by performing a simplified fit. The data consist of a single event at recoil energy $E_{\rm meas}=248~{\rm keV}$ on June 16, or at $t_{\rm meas}=167~{\rm day}$ with respect to the beginning of the year. (Since the inelastic DM signal is sensitive to the high-velocity portion of the local DM distribution, keeping track of the earth's motion around the sun is important.) The total number of expected signal events given a detector exposure $MT$ (in Ref.~\cite{LZ:2026axp} $MT=2.84~\rm t\, yr$) is
\begin{equation}
\begin{aligned}
N_s&=MT\int dE_R\,\varepsilon(E_R)\Big\langle\frac{dR}{dE_R}\Big\rangle\, ,
\end{aligned}
\end{equation}
where $\langle dR/dE_R\rangle$ is a time-averaging of Eq.~(\ref{eq:dRdER}) over the observational runtime and $\varepsilon(E_R)$ is the detector efficiency at the recoil energy $E_R$. We use an efficiency that reproduces the digitized LZ efficiency curve~\cite{LZ:2026axp} with $\epsilon(5.4\,{\rm keV})=0.05$ and rising to a plateau of 0.96 above approximately $10\,{\rm keV}$. At high energies, the efficiency falls off smoothly, reaching 0.5 at $269.9\,{\rm keV}$ and approaches zero beyond that point. The normalized signal density is a function of the reconstructed $E_{\rm meas}$  and $t_{\rm meas}$,
\begin{equation}
\begin{aligned}
p_s&=\frac{MT}{N_s}\int dE_R\,\varepsilon(E_{\rm meas})\frac{dR}{dE_R}g(E_{\rm meas}|E_R)\, ,
\end{aligned}
\end{equation}
where the measurement time encodes the DM velocity distribution used in the rate. The probability that a recoil of energy $E_R$ is reconstructed with energy $E_{\rm meas}$, $g(E_{\rm meas}|E_R)$, is a Gaussian of width
\begin{equation}
\begin{aligned}
\sigma^2(E_R)&=\sigma_{\rm stat}^2\left(\frac{E_R}{248~\rm keV}\right)+\sigma_{\rm sys}^2\left(\frac{E_R}{248~\rm keV}\right)^2\, .
\end{aligned}
\end{equation}
The uncertainties were reported to be $\sigma_{\rm stat}=\sigma_{\rm sys}=23~{\rm keV}$ at $248~\rm keV$~\cite{LZ:2026axp}. 

As a background we take a time-independent rate that follows an exponentially falling profile proportional to $\exp(-E_R/50~\rm keV)$, that integrates to $N_b=0.23$ expected background events over the LZ exposure. A normalized background density, $p_b$, can then be defined analogously to that of the signal.

\begin{figure}
\centering
\includegraphics[width=0.5\linewidth]{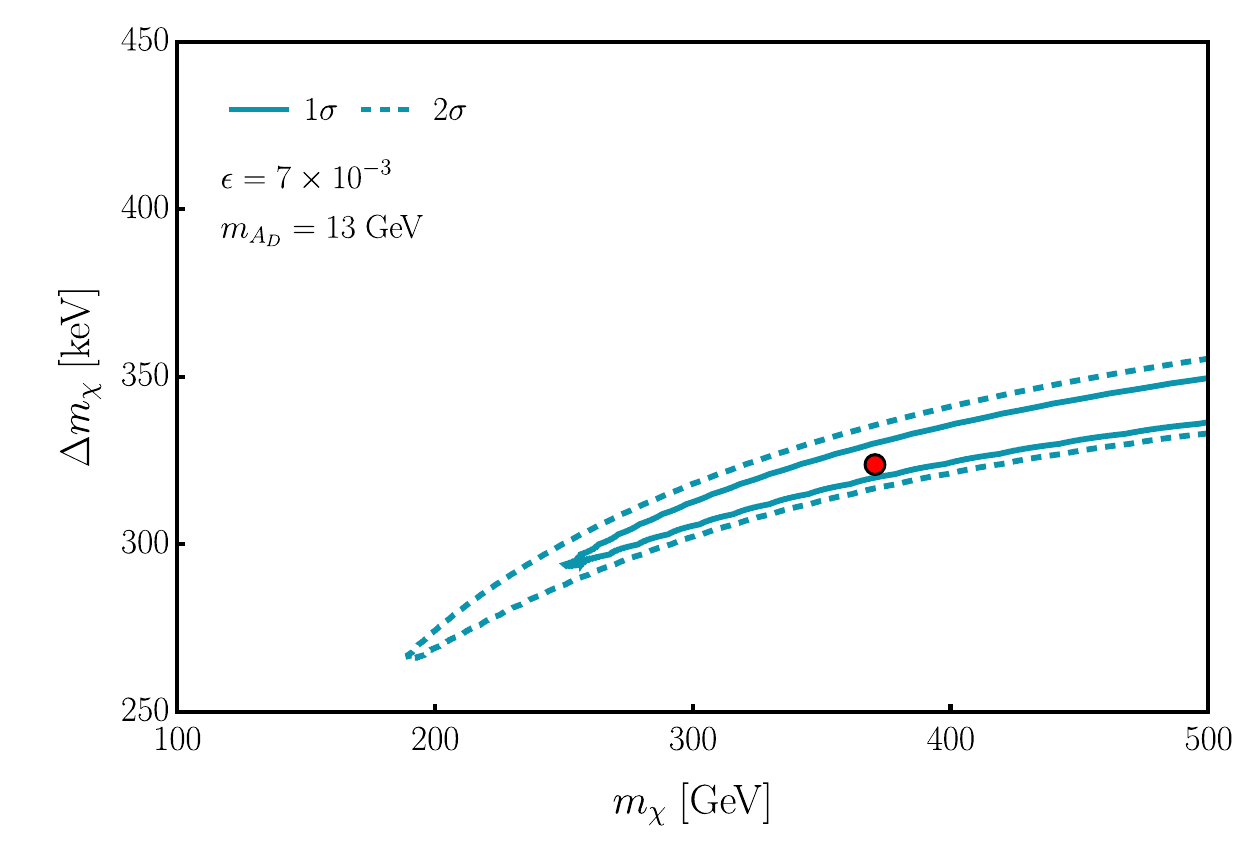}~\includegraphics[width=0.5\linewidth]{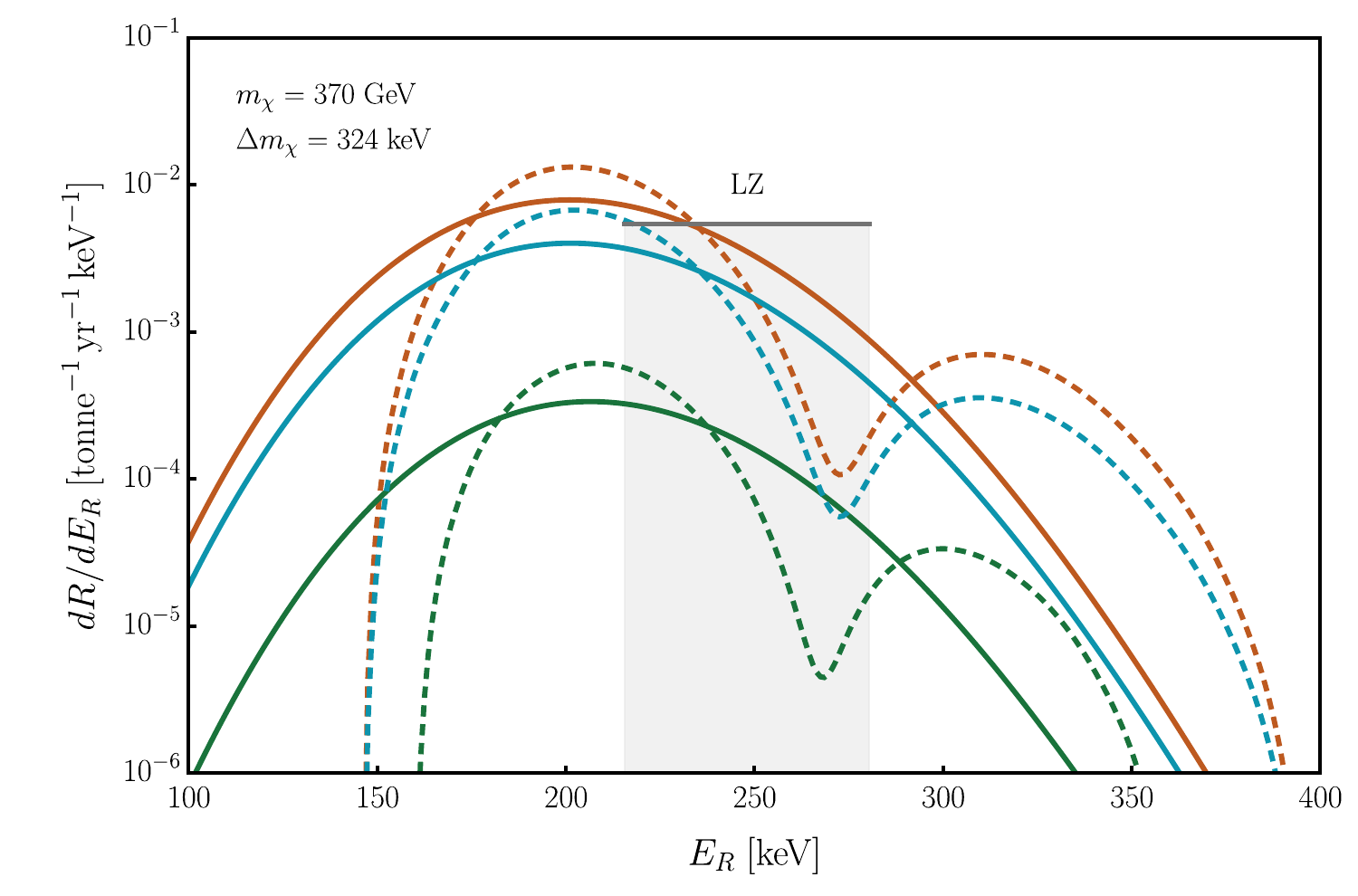}
\caption{Left: Preferred $1\sigma$ and $2\sigma$ regions of DM mass and splitting for $m_{A_D}=13\,{\rm GeV}$ and $\epsilon=7\times10^{-3}$. We only allow DM masses up to $500~\rm GeV$ since above this value it becomes challenging to explain the light neutrino masses in this model. The red point indicates our benchmark, $m_\chi=370\,{\rm GeV}$, $\Delta m_\chi=324\,{\rm keV}$ and $\sigma_p=1.42\times10^{-39}\,{\rm cm^2}$, giving an expected signal of $N_{s}=1$ during the LZ run. Right: The nuclear recoil spectrum for the selected benchmark. The blue curve shows the spectrum averaged over the LZ data collection period while the red and green show the spectrum averaged from April 1 to Sept. 30 and from Oct. 1 to March 31, respectively. The solid curves show the spectra with the detector efficiency and energy smearing described in the text while the dashed curves show the spectra that an idealized detector with unit efficiency and perfect energy resolution would observe.
}
\label{fig:DMmass_and_splitting}
\end{figure}

Given these ingredients, we compute the extended unbinned likelihood~\cite{Fox:2014kua},
\begin{equation}
L=e^{-(N_s+N_b)}\left[N_s\, p_s(E_{\rm meas},t_{\rm meas})+N_b\, p_b(E_{\rm meas})\right]\, .
\end{equation}
We can then determine regions in the $m_\chi$, $\Delta m_\chi$ parameter space preferred by the data at $1\sigma$ ($2\sigma$) by finding the region where $-2\Delta\log L<2.30$ ($-2\Delta\log L<6.18$). We show the resulting contours in Fig.~\ref{fig:DMmass_and_splitting} fixing $m_{A_D}=13~{\rm GeV}$ and $\epsilon=7\times10^{-3}$, while varying $g_D$ with $m_\chi$ so that the freeze-out condition of Eq.~(\ref{eq:FO}) is maintained. We do not show results for $m_\chi>500~\rm GeV$ because obtaining the desired light neutrino masses is difficult with DM masses that large.
We see that DM masses above $250~\rm GeV$ and mass splittings between $300$ and $400~\rm keV$ can account for the event seen at LZ through endothermic scattering. This is in broad agreement with other studies of the LZ event in the SHM in, e.g.,~\cite{Fan:2026kxx,Rodd:2026tyn,Cerdeno:2026qio}. Including a possible high-velocity DM component from a recent interaction with the Large Magellanic Cloud shifts the preferred mass splitting to larger values around $400$--$500\,{\rm keV}$.

We show the recoil spectrum in the right panel of Fig.~\ref{fig:DMmass_and_splitting}, fixing $m_\chi=370\,{\rm GeV}$ and $\Delta m_\chi=324\,{\rm keV}$. We make three choices of time period that we average over to show the spectrum: (i) the data collection period reported by LZ in Ref.~\cite{LZ:2026axp}, (ii) April 1 to Sept. 30 when the local DM velocity is increased, and  (iii) Oct. 1 to March 31 when the velocity is decreased. We note that there is a substantial difference in the rate as a function of time, which, as more data are collected, could be used to distinguish this model from other explanations of the LZ event~\cite{McCabe:2026crm}.

In the next section we will explore some of the other constraints on this model that come from collider searches for dark photons as well as high-energy neutrinos produced by the annihilation of DM captured in the sun.

\section{Other constraints}
\label{sec:otherconstraints}
\subsection{Collider tests}
As we have seen above, the requirement of generating light neutrino masses on the order of $0.01$ to $0.05~\rm eV$ pushes $m_{A_D}\gtrsim 10~\rm GeV$. This then implies that the kinetic mixing has to be of order $\epsilon\gtrsim10^{-3}$. LHCb~\cite{LHCb:2019vmc} and CMS~\cite{CMS:2019buh,CMS:2023hwl} have searched in this mass range for dark photons that decay to $\mu^+\mu^-$, with upper bounds of roughly
\begin{equation}
\epsilon\sqrt{\frac{{\rm Br}_{A_D\to\mu^+\mu^-}}{0.15}}\lesssim 10^{-3}
\label{eq:epsbound}
\end{equation}
for masses $10~{\rm GeV}\lesssim m_{A_D}\lesssim 60~{\rm GeV}$. The $\mu^+\mu^-$ branching fraction is normalized here to the standard dark photon value in this mass range of around 15\%. In this model, however, the second U(1)$_D$ Higgs, $\sigma^\prime$, can have components with masses of order a GeV. This allows for a new $A_D$ decay channel, $A_D\to h^\prime a^\prime$, to be the dominant decay mode. Its rate is
\begin{equation}
\begin{aligned}
\Gamma_{A_D\to h^\prime a^\prime}&=\frac{g_D^2}{12\pi} m_{A_D}\lambda^{3/2}(1,m_{h^\prime}^2/m_{A_D}^2,m_{a^\prime}^2/m_{A_D}^2)
\\
&\simeq\frac{1}{1.1\times10^{-12}~{\rm cm}}\left(\frac{g_D}{0.26}\right)^2\left(\frac{m_{A_D}}{10~\rm GeV}\right)\, ,
\end{aligned}
\end{equation}
where $\lambda(a,b,c)=a^2+b^2+c^2-2ab-2ac-2bc$ and we have taken $m_{h^\prime,a^\prime}\ll m_{A_D}$ in the last line. 

For simplicity, we assume CP conservation and that $m_{a^\prime}>m_{h^\prime}$. This means that $h^\prime$ generically mixes with the SM Higgs with a mixing angle $\theta$. Once produced,  $h^\prime$ decays through this mixing with a rate~\cite{Winkler:2018qyg,*Blackstone:2024ouf,*McKeen:2008gd},
\begin{equation}
\Gamma_{h^\prime}\simeq \frac{1}{3000~{\rm cm}}\left(\frac{\sin^2\theta}{10^{-10}}\right)\, ,
\label{eq:Gammahprime}
\end{equation}
for $m_{h^\prime}\simeq 1.1~{\rm GeV}$. Direct searches for Higgs-mixed scalars in this mass range limit $\sin^2\theta\lesssim 10^{-8}$--$10^{-7}$~\cite{LHCb:2016awg} and successful primordial nucleosynthesis requires $\sin^2\theta\gtrsim 10^{-15}$~\cite{Fradette:2017sdd}. After being produced in $A_D$ decay, $a^\prime$ decays to $h^\prime$ and SM states through an off-shell $A_D$. The $a^\prime$ decay rate is
\begin{equation}
\Gamma_{a^\prime}=\frac{g_D^2m_{a^\prime}^3}{4\pi^2m_{A_D}^4}\int_0^{m_{a^\prime}-m_{h^\prime}} \frac{dk^2}{\sqrt{k^2}} \lambda^{3/2}(1,m_{h^\prime}^2/m_{a^\prime}^2,k^2/m_{a^\prime}^2)\Gamma_{A_D}(k^2)\, ,
\end{equation}
where $\Gamma_{A_D}(k^2)$ is the $A_D$ width evaluated at invariant mass $k^2$. If $m_{a^\prime}-m_{h^\prime}<2m_\mu\ll m_{a^\prime}$, this is roughly
\begin{equation}
\begin{aligned}
\Gamma_{a^\prime}&=\frac{4\alpha g_D^2\epsilon^2(m_{a^\prime}-m_{h^\prime})^5}{15\pi^2m_{A_D}^4}
\\
&\simeq\frac{1}{6\times10^4~{\rm cm}}\left(\frac{g_D}{0.26}\right)^2\left(\frac{\epsilon}{5\times10^{-3}}\right)^2\left(\frac{10~\rm GeV}{m_{A_D}}\right)^4\left(\frac{m_{a^\prime}-m_{h^\prime}}{100~\rm MeV}\right)^5\, .
\end{aligned}
\label{eq:Gammaaprime}
\end{equation}
Therefore, for these parameters, at collider experiments $A_D$ primarily appears as missing energy. An invisible dark photon was searched for at BaBar~\cite{BaBar:2017tiz}, which rules out $\epsilon\gtrsim10^{-3}$ for $m_{A_D}<8~{\rm GeV}$. A CMS search for semi-visible dark photon decays loses efficiency when the decay lengths exceed around $500~{\rm cm}$~\cite{CMS:2023bay}. Direct searches for invisibly decaying dark photons with masses above about $8~{\rm GeV}$ are less constraining~\cite{Alonso-Gonzalez:2025xqg} than decay-agnostic constraints such as electroweak precision tests that limit $\epsilon\lesssim 0.03$~\cite{Hook:2010tw,*Curtin:2014cca}. Another test independent of the dark photon's decay final state comes from deep inelastic scattering (DIS) which restricts the mixing angle to be $\epsilon\lesssim 0.02$~\cite{Kribs:2020vyk} for $m_{A_D}\sim 10~{\rm GeV}$. A future TeV-scale $e^\pm p$ collider~\cite{LHeCStudyGroup:2012zhm} could improve this bound to roughly $\epsilon\lesssim 5\times10^{-3}$.

There is still a constraint from residual $A_D$ decays to $\mu$ pairs. The branching fraction for this is
\begin{equation}
\begin{aligned}
{\rm Br}_{A_D\to \mu^+\mu^-}&\simeq\frac{4\pi\alpha\epsilon^2}{g_D^2} \simeq 3.4\times10^{-5} \left(\frac{0.26}{g_D}\right)^2\left(\frac{\epsilon}{5\times10^{-3}}\right)^2
\\
&=3.4\times10^{-5} \left(\frac{\epsilon}{5\times10^{-3}}\right)^2\left(\frac{300~\rm GeV}{m_\chi}\right)\sqrt{\frac{4.4\times10^{-26}~\rm cm^3/s}{\langle\sigma v\rangle}}\, ,
\end{aligned}
\label{eq:BRmumu}
\end{equation}
where we have used Eq.~(\ref{eq:FO}) to replace $g_D$ with $m_\chi$ in the last equality. This weakens the visible dark photon bound of~(\ref{eq:epsbound}) by roughly an order of magnitude,
\begin{equation}
\epsilon\lesssim 1.8\times 10^{-2}\left(\frac{g_D}{0.26}\right)^{1/2}=1.8\times 10^{-2}\left(\frac{m_\chi}{300~\rm GeV}\right)^{1/4}\left(\frac{\langle\sigma v\rangle}{4.4\times10^{-26}~\rm cm^3/s}\right)^{1/8}\, ,
\end{equation}
again using Eq.~(\ref{eq:FO}) in the last equality. 

\begin{figure}[t]
     \centering
\includegraphics[width=.8\linewidth]{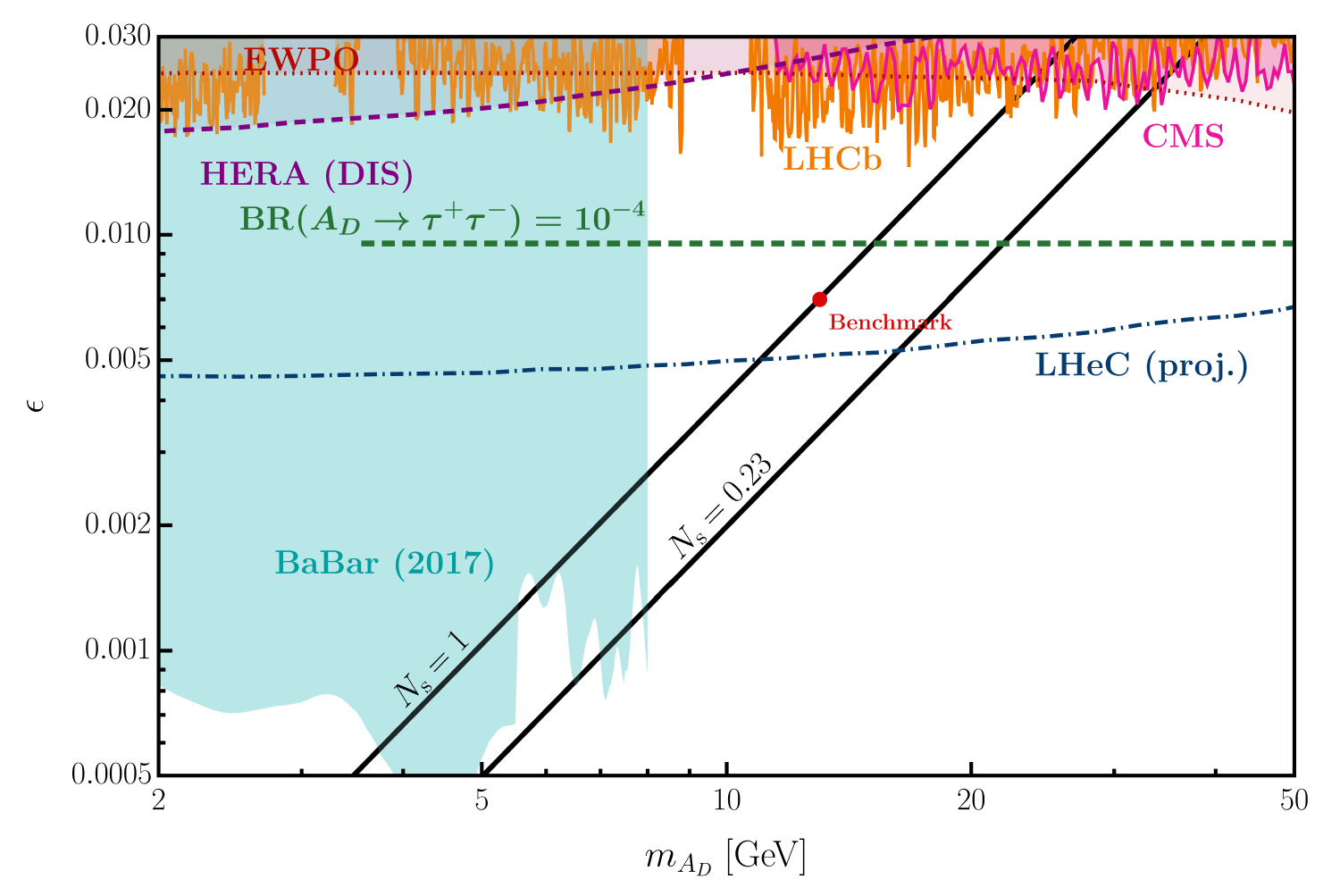}
     \caption{Values (black) in the $(m_{A_D},\epsilon)$ parameter space that lead to expected signals at LZ of $N_s=1$ and $0.23$ (equal to the total expected background) for DM mass and splitting corresponding to the benchmark in Fig.~\ref{fig:DMmass_and_splitting}, $m_\chi=370\,{\rm GeV}$, $\Delta m_\chi=324\,{\rm keV}$, and $g_D=0.29$. The red point indicates the selected benchmark dark photon mass and kinetic mixing, $m_{A_D}=13\,{\rm GeV}$, $\epsilon=7\times10^{-3}$, on the $N_s=1$ contour. Also shown are the relevant constraints from dark photon searches at BaBar~\cite{BaBar:2017tiz}, LHCb~\cite{LHCb:2019vmc}, and CMS~\cite{CMS:2019buh,CMS:2023hwl} along with indirect probes from HERA (DIS)~\cite{Kribs:2020vyk} and electroweak precision observables (EWPO)~\cite{Hook:2010tw,*Curtin:2014cca}. The projected sensitivity from DIS at the LHeC~\cite{Kribs:2020vyk} is also plotted.}
     \label{fig:epsvsmZD}
 \end{figure}

In Fig.~\ref{fig:epsvsmZD} we show the relevant limits on the dark photon mass and kinetic mixing along with the preferred values of those parameters to explain the LZ event.

\subsection{Solar capture and annihilation}
\label{sec:solarcapture}
As pointed out by Pospelov and Ramani~\cite{Pospelov:2026ewn} and further studied by Bose {\em et al.}~\cite{Bose:2026ndd}, inelastic DM with a mass splitting $\Delta m_\chi\lesssim 500~{\rm keV}$ is subject to strong constraints from capture in the Sun and subsequent annihilation to neutrinos. In our model, the DM is efficiently captured in the Sun. The annihilation rate then depends strongly on the thermalization of the DM which is sensitive to the {\em elastic} scattering cross section which is suppressed in this model by $(\delta_L-\delta_R)^2/m_\chi^2\sim 10^{-12}$. The exact dynamics are sensitive to the particular value of the elastic cross section~\cite{Lee:2026jxl,*Qi:2026vyp,Nguyen:2026lui,DiMauro:2026dqp,*Luengas:2026tlf}. In what follows, we will conservatively assume that the DM thermalizes inside the Sun after being captured, settling near the core and leading to a large amount of annihilation. Given that we require $m_N>2m_\chi$, the dominant annihilation channel is to an $A_D$ pair ($s$-channel $\chi_1\chi_1$ annihilation to scalars is suppressed by the same factor as the elastic scattering cross section). Given $m_{A_D}$ on the order of 10-15~$\rm GeV$, a vanilla dark photon that decays only to SM final states would result in a substantial amount of $b\bar b$ and $\tau^+\tau^-$ pairs in the final state, leading to a flux of hard neutrinos in conflict with null observations from IceCube. However, this model's main dark photon decay mode is to $h^\prime a^\prime$ which, similarly to terrestrial bounds, allows for the solar neutrino constraints to be weakened.

The $A_D\to \tau^+\tau^-$ branching fraction is the same as for muons in Eq.~(\ref{eq:BRmumu}). Avoiding the constraints from IceCube requires reducing the prompt neutrino flux by a factor of $\sim10^4$~\cite{Nguyen:2026lui}, rescaling their cross section limits to our benchmark value. The $\tau^+\tau^-$ channel is evidently safe for these parameters, as long as $h^\prime$ and $a^\prime$ have masses on the order of a GeV (and less than $2m_\tau$) so that they decay to light leptons and hadrons on length scales small compared to the size of the sun. In that case, the final states in this annihilation and decay chain are stopped and the resulting neutrinos are soft, falling beneath backgrounds at IceCube. Given the decay rates in Eqs.~(\ref{eq:Gammahprime}) and~(\ref{eq:Gammaaprime}), even with boosts $\gamma\sim{\cal O}(1000)$ the $\mu^\pm$ and hadrons produced in $h^\prime$ and $a^\prime$ decays are within the sun where they stop in $\lesssim 0.1~\rm ns$~\cite{Cirelli:2005gh} for kinetic energies above a $\rm GeV$ in the sun's plasma. Neutrinos from these stopped particles have been identified as signatures of DM annihilation in the sun previously~\cite{Rott:2012qb,*Bernal:2012qh,*Rott:2015nma}.

We can therefore see that for parameters that are required to explain the LZ event in this model, prompt neutrinos from $A_D$ pairs produced in DM annihilation in the sun fall below the limits set by IceCube while the dominant $A_D$ decay mode results in light hadrons and leptons that decay at rest inside the sun, leading to neutrinos with energy below about a GeV. That said, this is subject to the conservative assumption that the DM thermalizes efficiently after being captured.

\section{Conclusions}
\label{sec:conc}
In this paper we have demonstrated a model of inelastic DM that can explain the high-energy event seen by the LZ experiment, where the value of the mass splitting required by the data, $\Delta m_\chi\simeq 300~{\rm keV}$, is directly tied to the mass scale of the light neutrinos, $m_\nu=0.01$--$0.05~\rm eV$. We made use of a spontaneously broken U(1)$_D$ which naturally realizes inelastic DM when the associated gauge boson kinetically mixes with the photon. Lepton number is softly broken in the scalar potential by a field that also carries U(1)$_D$ charge which relates the DM mass splitting to the value of a pseudo-Dirac sterile neutrino mass splitting. The sterile neutrino's mass splitting in turn generates light neutrino masses through the inverse seesaw mechanism.

The connection to the light neutrino masses favours DM masses below $500~\rm GeV$ and, importantly, a dark photon mass above about $10~\rm GeV$. To obtain a sizeable direct detection signal at LZ requires a kinetic mixing angle larger than about $10^{-3}$ and DM mass above $250~\rm GeV$. To avoid the strong limits from terrestrial searches for dark photons as well as the very strong limits that arise from DM annihilating to energetic neutrinos in the sun required us to extend the U(1)$_D$ breaking to involve two Higgs fields. This implies a dark photon decay chain involving $\rm GeV$-scale bosons which are long-lived on collider scales but short-lived on the scale of the sun. Collider searches as well as constraints from solar neutrinos are thereby substantially weakened. 

This scenario makes several predictions that can be tested over the coming years. First, more events are expected as LZ collects data, of course. Knowledge of the spectrum could help to pin down the DM mass which this model would expect to be below around $500~\rm GeV$. The preferred DM mass and splitting lead to a large annual modulation of the signal as seen in Fig.~\ref{fig:DMmass_and_splitting}. Second, it favours a dark photon with mass $10~{\rm GeV}\lesssim m_{A_D}\lesssim 30~{\rm GeV}$ and kinetic mixing $10^{-3}\lesssim \epsilon\lesssim 10^{-2}$ that decays essentially invisibly when produced at colliders. In addition to classic missing energy signatures, this can be searched for with decay-agnostic probes of dark photons, for instance with increased electroweak precision from a ``Tera-Z factory''~\cite{Liu:2017zdh} or by looking at deviations in DIS at a future $ep$ collider~\cite{Kribs:2020vyk}. Lastly, the cascade decays of the dark photons produced in DM annihilation in the sun in this setup lead to muons, pions, and kaons that stop and decay at rest. The neutrinos from these processes can be searched for at a variety of neutrino telescopes.

In Sec.~\ref{sec:cosmo}, we outlined a relatively simple cosmological history that could explain the DM abundance through freeze-out, relating the U(1)$_D$ coupling to the DM mass. To explain the LZ event with endothermic scattering, we had to resort to a transition dipole between $\chi_1$ and $\chi_2$ (which is actually not unexpected in the presence of a kinetic mixing with the photon). This is of course not the only possible cosmological history and, e.g., asymmetric DM with a large annihilation rate is not necessarily excluded. Additionally, exothermic $\chi_2\to\chi_1$ scattering could also account for the LZ observation which would require a different cosmological history with freeze-in being favoured~\cite{deLima:2026shq}. We defer the detailed study of such extensions of this model to future work.

\acknowledgments

We thank David Morrissey for helpful discussions. This work is supported by Discovery Grants from the Natural Sciences and Engineering Research Council of Canada (NSERC). TRIUMF receives federal funding via a contribution agreement with the National Research Council (NRC) of Canada. DT is supported by the UK Science and Technology Facilities Council (STFC) under grant ST/X000605/1.
 
\bibliography{draft}
\end{document}